\def\USEACHEMSO{0} %

\if\USEACHEMSO1
\documentclass[journal=jctcce,manuscript=article,%
email=false,%
]{achemso}
\else
\documentclass[aip,notitlepage,%
jcp,
tightenlines,
twocolumn,
reprint,%
floatfix]{revtex4-2} 
\fi

\usepackage[utf8]{inputenc}
\usepackage[T1]{fontenc} 
\usepackage{stix}
\usepackage[version=3]{mhchem}
\usepackage{hyperref}
\usepackage{units}

\usepackage{booktabs}
\usepackage{dcolumn}%

\usepackage{xspace}
\usepackage{verbatim}
\usepackage{xstring}

\let\oldtheequation\theequation
\makeatletter
\def\tagform@#1{\maketag@@@{\ignorespaces#1\unskip\@@italiccorr}}
\renewcommand{\theequation}{(\oldtheequation)}
\makeatother 

\if\USEACHEMSO1
\fi

\graphicspath{{pics}}

\usepackage{listings}
\usepackage{tabularx}

\usepackage{todonotes}
\usepackage{xcolor}
\usepackage{morefloats}
\usepackage{capt-of}
\newcommand{\matr}[1]{\ensuremath{\mathbf{#1}}}
\newcommand{\braket}[2]{\ensuremath{ \langle #1 | \, #2  \rangle }}

\newcommand{\ket}[1]{\ensuremath{  | {#1} \rangle}} 
\newcommand{\bra}[1]{\ensuremath{\langle {#1} | }}

\newcommand{\matrixe}[3]{\ensuremath{ \langle{#1} | {#2} | {#3} \rangle }}

\newcommand{\icm}{cm^{-1}}

\newcommand{\dd}{\ensuremath{\mathrm{d}}}
\newcommand{\ii}{\ensuremath{\mathrm{i}}}

\newcommand{\lit}[1]{Ref.~\mbox{[\!\!\citenum{#1}]}\xspace}

\if\USEACHEMSO1
    \newenvironment{widetextnolines}
        {\par}
        {\par}
\else
    \newenvironment{widetextnolines}
        {\par\onecolumngrid}
        {\par\twocolumngrid}
\fi
    
\definecolor{CBdblue}{RGB}{5,113,176}

\makeatletter
\AtBeginDocument{%
    \counterwithin*{paragraph}{subsection}
    
    \renewcommand{\p@paragraph}{\p@subsection\thesubsection.}
    
}
\makeatother

\if\USEACHEMSO0
\begin{document}
\fi

\title{Tensor Network Methods for Excited States: From Vibrations to Electrons
}
\author{Brieuc Le D\'e~}
\affiliation{Department of Chemistry and Biochemistry, University of California, Merced, CA 95343, USA}

\author{Julian Stetzler~}
\affiliation{Department of Chemistry and Biochemistry, University of California, Merced, CA 95343, USA}

\author{Madhumita Rano~}
\affiliation{Department of Chemistry and Biochemistry, University of California, Merced, CA 95343, USA}

\author{Henrik R.~Larsson}
\affiliation{Department of Chemistry and Biochemistry, University of California, Merced, CA 95343, USA}
\email{larsson [a t] ucmerced . e$\delta$u}

\if\USEACHEMSO1
\begin{document}
\fi

\begin{abstract}
Computing individual excited states provides direct access to energies and wavefunctions needed to interpret molecular spectra but targeting these states remains challenging in regions with a high density of states. In this Perspective, we discuss tensor network methods for directly computing discrete vibrational, vibronic, and electronic excited states. We compare approaches based on modifications of variational ground-state optimization with adaptations of matrix-vector eigensolvers, emphasizing their capabilities, limitations, and common underlying principles. In particular, we discuss how approximate shift-and-invert transformations combined with subspace methods enable the direct computation of all excited states in a targeted energy window. 
Using one common eigensolver implementation, 
we illustrate these approaches with applications to molecular vibrations, vibronic states, and electronic excited-state potential energy curves. We also compare current state-of-the art tensor network eigensolvers, particularly FEAST and inexact Lanczos, propose extensions, and highlight common design philosophies.
Finally, we discuss remaining difficulties and outline opportunities to address remaining central challenges of computing excited tensor network  states.
\end{abstract}

\maketitle
\section{Introduction}
\label{sec:intro}

Tensor network state (TNS) methods are numerical approaches used in various fields for \textit{ab initio} simulations of complex systems.\cite{Solving2024glaser,Tensor2026jahromia} 
This includes condensed matter physics,~\cite{Stripe2017zheng,Fragmented2025baldelli,Entanglement2025lootens} %
materials,~\cite{Systematic2022cui,Tensor2025schmoll,Quantitative2025vrancken} %
electronic structure,~\cite{Entangled2013kurashige,Tensor2015szalay,Multireference2017freitag,Matrix2022larsson,Chromium2022larsson,Tensor2024menczer,Classical2026zhai} 
electron dynamics,~\cite{Electron2021baiardi,wahyutamaSimulatingRealTimeMolecular2024,Localized2026wahyutama,Attosecond2026geng} 
nuclear-electronic structure,~\cite{Nuclearelectronic2020muolo,DMRG2026sun}
molecular quantum dynamics,~\cite{FirstPrinciples2004wu,Deciphering2026mendive-tapia} vibronic structure,~\cite{larsson2500VibronicEigenstates2024} vibronic dynamics,~\cite{Photoinduced2004viel,Photoionizationinduced2006viel,Decoherence2012westermann,Dynamical2017larsson,TimeDependent2024freibert,larsson2500VibronicEigenstates2024}  vibrational structure,~\cite{Calculation2006meyer,State2008manthe,Calculating2014leclerc,larssonComputingVibrationalEigenstates2019} surface chemistry,~\cite{Multiconfigurational2004vanharrevelt,Rotational2016fuchsel,Hierarchical2020fischer,Full2025shi}
and open quantum systems,~\cite{Coherent2008wang,Efficient2010prior,Compact2012bonfanti,Dynamics2024picconia,Extending2024ledea,Managing2024lede,Tensor2026lacroixa} among others. %

TNS methods are based on the compact representations of the many-body wavefunction.
Particularly mature are ``loop-free'' TNSs, which allow for efficient tensor network contractions.
Examples of such TNSs include
matrix product states (MPSs), tree tensor network states (TTNSs) and states approximated by the canonical polyadic (CP) decomposition. 
In many cases, 
these wavefunction ans\"atze mitigate or damp the exponential scaling associated with the many-body Hilbert space.\cite{Colloquium2010eisert,Abinitio2015olivares-amaya,Tree2026barthel,Multilayer2008manthe}
Several algorithms have been developed to use TNSs to solve the time-independent and time-dependent Schrödinger equations, including the density matrix renormalization group (DMRG) algorithm,~\cite{Density1992white,Vibrational2017baiardi} the multiconfigurational time-dependent Hartree (MCTDH) method,~\cite{Multiconfigurational1990meyer,Multiconfiguration2000beck} along with its multi-layer (ML-MCTDH) version,~\cite{Multilayer2003wang,Multilayer2008manthe,Multilayer2011vendrell,larssonTensorNetworkView2024} and algorithms based on hierarchical canonical decompositions.\cite{Calculating2014leclerc,Using2018thomas}
These algorithms are now well established for computing ground states of molecular Hamiltonians using the DMRG~\cite{Vibrational2017baiardi,larssonComputingVibrationalEigenstates2019} with recent developments enabling the computation of thousands of vibrational eigenstates,~\cite{larssonComputingVibrationalEigenstates2019} as well as for studying quantum dynamics using 
the time-dependent variational principle.\cite{Unifying2016haegeman,Dynamical2017larsson,LargeScale2019baiardi,TimeDependent2026xiea,Molecular2026gattia} 

Less attention has been devoted to direct computation of excited states, which bear crucial information for understanding peaks in spectra,~\cite{Dynamics2007vendrell,larssonStateresolvedInfraredSpectrum2022,Coupling2022schroder,Deciphering2026mendive-tapia}
electronic and vibrational excited structure,~\cite{Minimal2020larssona} chemical bonding~\cite{Chromium2022larsson,Deciphering2026mendive-tapia} and photochemistry,~\cite{Ultrafast2018falahati,Role2020shen,Thermofieldbased2021fischer,Internal2024green} among others.
Discrete eigenstate computations provide access to individual energies and wavefunctions, which is particularly useful for state assignments, characterizations, and state-specific observables. On the contrary, indirect approaches based on time propagation or linear response cannot give 
information of all observables of interest.

Although highly relevant, discrete excited states remain difficult to compute. Often, spectral excited regions of interest exhibit a high density of states, many of which do not contribute to a given observable, such as IR-inactive states in vibrational spectra or optically dark states in electronic absorption spectra. Identifying and targeting states with specific physical properties of interest can therefore be challenging in such dense spectral regions. Furthermore, the presence of many states closely spaced in energy makes the optimization of individual excited states difficult, as near degeneracies increase the risk of state flipping during optimization. Nevertheless, these regions may contain many individual states of significant interest, motivating the development of advanced and robust algorithms to target excited states.

While fewer developments have been made in excited-state computations compared with other applications, such as quantum dynamics and response function computations, significant progress has been achieved in recent years, particularly in vibrational structure and condensed matter physics. In this Perspective, we briefly review algorithms using tensor network methods that directly target excited states, rather than indirect approaches based on dynamical response functions or ground-state perturbations. We illustrate their general applicability to vibrational, vibronic and electronic systems through examples from our own work. In addition, we benchmark extensions of the FEAST algorithm with the inexact Lanczos method, and demonstrate how the same numerical implementation can be used for both vibrational and electronic problems through different interfaces to the respective TNS codes.

The outline of this Perspective is as follows: in \autoref{sec:tns} we provide a brief introduction of tensor network methods, and in \autoref{sec:methods} we review existing algorithms that allow to directly target excited states. We divide this Section in two parts: (1) variations of variational ground-state-based approaches and (2) adaptations of matrix-vector algebra excited-states algorithms to TNSs.
We then illustrate selected algorithms in \autoref{sec:examples} by targeting excited vibrational, vibronic, and electronic states using one common TNS interface.
We conclude in \autoref{sec:conclusions}. 

\section{Tensor network state methods}
\label{sec:tns}
\begin{figure*}[!ht]
    \centering
    \includegraphics[width=0.8\linewidth]{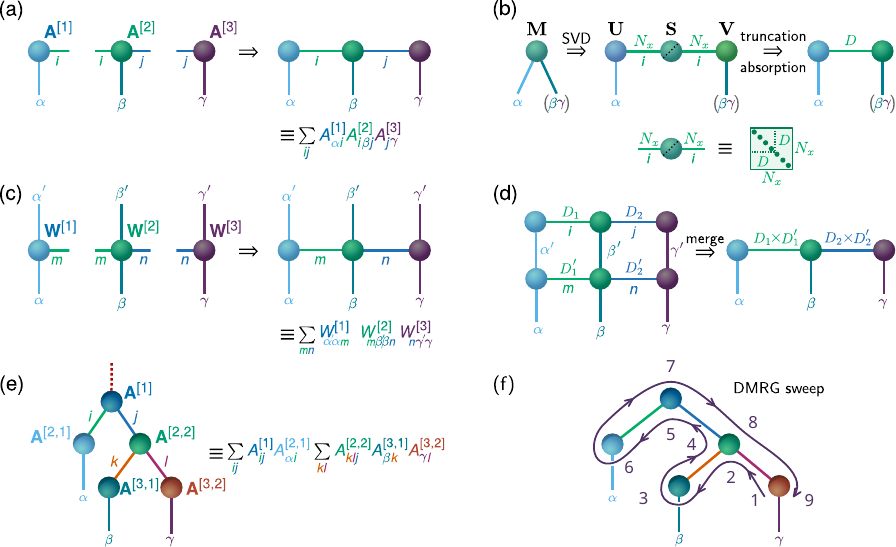}
    \caption{Tensor network diagrams. (a) Example of a matrix product state (MPS) for three degrees of freedom; compare with \autoref{eq:TNScoef}.
    (b) Singular value decomposition (SVD) example of \matr{M} for an overall 3-dimensional state; compare with \autoref{eq:svd}. The \matr{S} matrix is diagonal, which explains the same index $i$ in the diagram. $(\beta \gamma)$ denotes the combined index. The dimension that the  index $i$ spans is denoted $N_x$ and $D$ is the truncated dimension. 
    (c) Example of a matrix product operator (MPO).
    (d) Application of $\hat H$ onto $\ket{\Psi}$ represented as the application of an MPO onto MPS. This results in a contracted, new MPS with increased bond dimension. %
    (e) Example of a tree tensor network state (TTNS); compare with \autoref{eq:TTNScoef}. The red dashed bond represents the state index for state-averaging. 
    (f) Example of a DMRG sweep schedule for a TTNS (purple path; starting in the lower right corner). For each number, the corresponding closest tensor is optimized.}
    \label{fig:tns_intro}
\end{figure*}

In this Section, we provide a brief outline of loop-free tensor network states and introduce the corresponding notation. For more details, we refer to recent tensor network reviews.\cite{Low2012chan,Practical2014orus,Tensor2023banuls,Solving2024glaser,larssonTensorNetworkView2024,larssonAccurateFullDimensionalComputations2026}
In the standard full configuration interaction/direct product basis approach, the $F$-dimensional state $\ket{\Psi}$ is expanded in terms of direct products of orthonormal "primitive" basis states $\bigl\{\ket{\chi_{\nu_f}^{(f)}}\bigr\}_{\nu_f = 1}^{N_f}$ of finite size $N_f$ for each degree of freedom $f \in [1,F]$. This state is thus written as 
\begin{equation}
  \ket{\Psi} = \sum_{\nu_1=1}^{N_1} \sum_{\nu_2=1}^{N_2} \cdots \sum_{\nu_F=1}^{N_F} C_{\nu_1 \nu_2 \dots \nu_F} \bigotimes \limits_{f=1}^{F} \ket{\chi_{\nu_f}^{(f)}},
\end{equation}
with all of the state information stored in the $F$-dimensional coefficient tensor \matr{C}.
For simplicity, in the following we assume that the state is real-valued.

The central idea of TNSs is to approximate $\matr C$ through multiple contractions of small-dimensional tensors.
One of the simplest TNSs is the matrix product state (MPS), which is also known as tensor train. We illustrate it by a state describing three degrees of freedom expressed in a direct-product basis consisting of $\{\ket{x_\alpha}\}$, $\{\ket{y_\beta}\}$ and $\{\ket{z_\gamma}\}$ with basis sizes $N_x$, $N_y$ and $N_z$, respectively. For (ro-)vibrational problems, these bases are often given by grid-based discrete variable representations (DVRs),~\cite{Discretevariable2000light,PhaseSpace2018tannor}
whereas for electronic problems, they correspond to spatial orbital occupations in Fock space, leading to $N_x=N_y=N_z=4$ possible spin configurations.  %
In both cases,
the state is then written as
\begin{equation}
  \ket{\Psi} = \sum_{\alpha=1}^{N_x} \sum_{\beta=1}^{N_y} \sum_{\gamma=1}^{N_z} C_{\alpha \beta \gamma} \ket{x_\alpha y_\beta z_\gamma},
\end{equation}
for which the MPS approximation reads
\begin{equation}
  C_{\alpha \beta \gamma} \approx \sum_{i=1}^D \sum_{j=1}^D A_{\alpha i }^{[1]} A_{i \beta j }^{[2]} A_{j \gamma}^{[3]}.
  \label{eq:TNScoef}
\end{equation}
In contrast to the physical indices $\alpha$, $\beta$, and $\gamma$ that belong to a single tensor,
the newly introduced shared indices $i$ and $j$
that connect neighboring tensors can be regarded as enumerating virtual ``renormalized'' bases, which we discuss later below \autoref{eq:svd}.
Summing over the virtual indices recovers the coefficient tensor \matr{C}.
The summation limits of the virtual indices are called bond dimensions, also named ranks, and referred to as $D$, $m$, or $\chi$.
In MCTDH notation, the bond dimension corresponds to the number of single-particle functions (SPFs), $n_{\mathrm{SPF}}$.
In the following, we will use TNS notation and use $D$ to denote the tensor sizes. In practice, $D$ can change for each index in a TNS. We then use $D$ to denote the maximum used bond dimension. 

To facilitate the illustration of tensor contractions as shown in \autoref{eq:TNScoef}, we commonly use diagrams.
Some examples are shown in \autoref{fig:tns_intro}, where the previously discussed MPS decomposition from \autoref{eq:TNScoef} is displayed in panel (a).
In such diagrams, we represent tensors as nodes and their indices as ``bonds'', hence the name ``bond dimension'' for the virtual indices/bonds. 
A dangling bond represents a physical degree of freedom, whereas a shared bond represents a virtual degree of freedom. Similar to Einstein's summation notation, we contract/sum over bonds that are shared between tensors. 

\begin{figure}[!ht]
    \centering
        \includegraphics[width=1.0\linewidth]{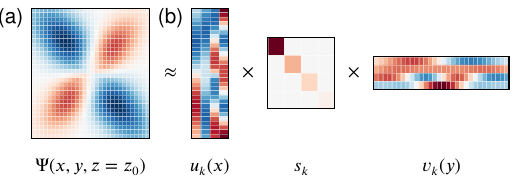}
    \caption{Wavefunction compression using the singular value decomposition (SVD).  (a)  The wavefunction $\Psi(x,y,z=z_0)$ is represented as a matrix of size $30\times30$. 
    (b) The SVD approximates it to three matrices of size $30 \times D$, $D \times D$ and $D \times 30$ with $D=4$. These matrices contain new  basis functions $u_k(x)$, the weights $s_k$, and $v_k(y)$, respectively.} %
   \label{fig:svdPsi}
\end{figure}

The numerical efficiency of TNSs relies on restricting the bond dimension, which controls the maximum correlation or entanglement described across each bond. 
Given an $F$-dimensional tensor, the required bond dimensions for an MPS can be revealed by a sequence of $F$ singular value decompositions (SVDs).
For instance, the three-dimensional coefficient tensor $C_{\alpha\beta\gamma}$ can first be reshaped into a matrix $\matr M$ of size $N_x \times (N_y\cdot N_z)$ with entries $M_{\alpha,(\beta\gamma)}=C_{\alpha\beta\gamma}$, where $(\beta\gamma)$ denotes a combined index. We then can apply the SVD to the matrix \matr{M}, giving
\begin{equation}
  \matr{M}= \matr{U} \matr{S} \matr{V} ,
  \label{eq:svd}
\end{equation}
where $\matr{U}$ and $\matr{V}$ contain the left and right singular vectors, respectively, and $\matr{S}$ is a diagonal matrix that contains the singular values, also named Schmidt coefficients.\footnote{ 
For simplicity, we do not follow the usual definition of $\matr{M}= \matr{U} \matr{S} \matr{V}^\dagger$ but instead use $\matr{M}= \matr{U} \matr{S} \matr{V}$}
A diagrammatic representation of this is shown in \autoref{fig:tns_intro}(b). 
The key point is that, when entanglement between $\alpha$ (represented by $\matr U$) and the remaining degrees of freedom (represented by $\matr{V}$) is low, only a few singular values have significant amplitudes and all other ones can be discarded.
This leads to a dramatic data reduction as it chops the matrices $\matr U$ and $\matr{V}$ of sizes $N_x\times N_x$ and $N_x \times (N_y\cdot N_z$) into thin/tall matrices of sizes $N_x\times D$ and $D \times (N_y\cdot N_z$).
The overall computational scaling changes accordingly.
This is central to tensor network methods, as it allows the state to be compressed by limiting the bond dimensions. 
\autoref{fig:svdPsi} illustrates this for our three-dimensional example
by SVD-decomposing $\Psi(x,y,z)$  for a fixed $z=z_0$.
For the shown $\Psi(x,y,z_0)$, only $D=4$ is required  to give a relative wavefunction (energy) error of only $4\%$ ($0.16\%$). Assuming $N_x=N_y=30$ grid points, the amount of data is then reduced from $30^2=900$ to $2 \cdot 30 \cdot 4 = 240$ elements.
\autoref{fig:svdPsi}(b) also illustrates that $\matr U$ and $\matr V$ can be interpreted as defining new basis functions $u_k(x)$ and $v_k(y)$, respectively.
This basis interpretation is crucial and the functions are called renormalized basis functions in DMRG language and single-particle functions (SPFs) in MCTDH language.

To obtain the full MPS, we first absorb $\matr S$ in $\matr U$, which then turns into the first MPS tensor. Then we reshape $\matr V$ into $\widetilde M_{(i \beta),\gamma}$ and decompose it using another SVD, yielding $\widetilde U_{(i\beta),j}$ and $\widetilde V_{j\gamma}$. After truncation at bond dimension $D$ and absorption of the diagonal singular value matrix, we obtain all three MPS tensors, $\matr{U}$, $\matr{\tilde U}$ and $\matr{\tilde V}$. 
Repeating this procedure allows any $F$-dimensional coefficient tensor \matr{C} to be approximated as an MPS. %

Compared to states expressed as MPSs, matrix representations of operators can be expressed in a similar way by matrix product operators (MPOs), as illustrated in \autoref{fig:tns_intro}(c). Each local MPO tensor has two physical dimensions, corresponding to the bra and ket dimensions.
For vibrational dynamics, we often express
Hamiltonians in a sum-of-products (SoPs) form, which corresponds to MPOs that are diagonal with respect to their virtual bond indices.\cite{larssonTensorNetworkView2024}
Using MPOs, the application of an operator to a state, $\hat H \ket{\Psi}$, is illustrated by the diagram in \autoref{fig:tns_intro}(d).
Note that the bond dimension generally increases after applying $\hat H$ to $\ket \Psi$. Consequently, this operation is often followed or combined by compressions via SVDs to constrain the bond dimension. Alternatively, a compressed MPS can be obtained directly through variational optimization of $\hat H\ket{\Psi}$ without explicitly constructing the enlarged MPS. This optimization follows the DMRG scheme described below. 

An MPS representation is not unique, since an invertible matrix and its inverse can be inserted between two tensors without changing the represented wavefunction. This defines a gauge freedom that can be used to include orthogonality conditions without changing the represented state. To illustrate this for our three-dimensional example, we first introduce the left and right renormalized basis states
\begin{equation}
     \ket{L_i} = \sum_\alpha A_{\alpha i}^{[1]} \ket{x_\alpha}, \qquad \ket{R_j} = \sum_\gamma A_{j\gamma}^{[3]}
    \ket{z_\gamma}.
\end{equation}
We then can write the 
wavefunction as
\begin{equation}
    \ket{\Psi} = \sum_{i\beta j} A_{i\beta j}^{[2]} \ket{\Phi_{i\beta j}},
    \label{eq:tns_sweep1}
\end{equation}
with the configurations defined as 
\begin{equation}
    \ket{\Phi_{i\beta j}} = \ket{L_i}\otimes\ket{y_\beta}\otimes\ket{R_j} = \sum_{\alpha\gamma}
    A_{\alpha i}^{[1]} A_{j\gamma}^{[3]}\ket{x_\alpha y_\beta z_\gamma}.
\end{equation}
Due to the gauge freedom described above, the tensors surrounding the tensor in the middle can be chosen to satisfy the orthogonality conditions
\begin{equation}
    \sum_\alpha A_{\alpha i}^{[1]}
    A_{\alpha\tilde{i}}^{[1]}
    = \delta_{i\tilde{i}}, \qquad
    \sum_\gamma A_{j\gamma}^{[3]}
    A_{\tilde{j}\gamma}^{[3]}
    = \delta_{j\tilde{j}}.
\end{equation}
These are called left- and right-orthogonality conditions, respectively, and ensure that the renormalized basis states are orthonormal. Consequently, the configurations $\ket{\Phi_{i\beta j}}$ form an orthonormal basis for the local optimization space. 
The MPS is then said to be in mixed-canonical form, with the second tensor as the orthogonality center, or root tensor. In general, this unitary transformation is called canonicalization. %
It can be performed using QR or SVD decompositions without changing the represented wavefunction.

To obtain ground states,
the one-site DMRG is a variational algorithm that optimizes an MPS by sequentially updating its local tensors one by one, while keeping all others constant. 
The mixed-canonical form is particularly useful for DMRG optimization. Inserting the MPS expansion above, with the basis defined in \autoref{eq:tns_sweep1}, into the time-independent Schrödinger equation %
reduces the problem to an effective eigenvalue equation for the elements of $A_{i\beta j}^{[2]}$. The effective eigenvalue problem is usually solved using the Davidson algorithm.\cite{Iterative1975davidson} 
The canonical center is then moved from the current root tensor,  $A_{i\beta j}^{[2]}$, to its nearest neighbor, which then is optimized through diagonalizing the Hamiltonian represented by the MPS renormalized basis. 
Applying this procedure successively from left to right and from right to left constitutes a DMRG sweep and can be viewed as an alternating least squares optimization of the full state.
To improve numerical convergence and to escape local minima, the DMRG optimization can also be performed in the two-site approach, where two neighboring tensors are contracted to create a larger two-site tensor. The two-site tensor is then optimized using diagonalization, followed by an SVD to obtain two updated MPS tensors. %

As each tensor in an MPS is connected to its nearest neighbors, MPSs are good in describing linear systems such as electrons in linear molecules. 
General molecules and particularly vibrations are often better described by tree-like decompositions that enable more flexible connections between tensors,~\cite{larssonTensorNetworkView2024}
and that allow to account for different levels of coupling between strongly and weakly interacting molecular modes.  
Such decompositions are realized by the hierarchical Tucker format or tree TNS (TTNS), which is the ansatz employed in the multi-layer MCTDH (ML-MCTDH) method. 
For instance, a TTNS of the three-dimensional coefficient tensor can be realized by three layers and two main branches as shown in \autoref{fig:tns_intro}(e):
\begin{equation}
  C_{\alpha \beta \gamma} \approx \sum_{ij} A_{ij}^{[1]}  A_{\alpha i}^{[2,1]} \sum_{kl}  A_{klj}^{[2,2]} A_{\beta k}^{[3,1]} A_{\gamma l}^{[3,2]}.
  \label{eq:TTNScoef}
\end{equation}
In this notation,
$l$ in $\mathbf{A}^{[l,\kappa]}$
refers to the layer and $\kappa$ to the horizontal position in the layer. The original MCTDH wavefunction ansatz only has two layers, whereas the ML-MCTDH ansatz has an arbitrary number of layers. 
Compared to the MPS format, 
the tensor 
$A_{klj}^{[2,2]}$ connects here three tensors instead of only two in the MPS format, which incorporates more modal correlations. %
The central algorithms used for tensor contraction, canonicalization and optimization described for MPSs can be straightforwardly extended to TTNSs and tree tensor network state operators (TTNOs).\cite{larssonTensorNetworkView2024} As for MPSs, the orthogonality center can be moved between neighboring tensors of a TTNS. For instance, a DMRG sweep is represented in \autoref{fig:tns_intro}(f) where the orthogonality center moves along the tree to optimize tensors.  The sweep is based on an Euler tree traversal, and leads to each tensor being optimized as many times as it has virtual bonds. In contrast to sweep-based tensor network algorithms, traditional ML-MCTDH keeps the orthogonality center fixed at the root of the tree, as the orthonormality of the SPFs is maintained at all layers during the propagation.

Another wavefunction ansatz related to MPSs is the canonical polyadic decomposition (CP), which is based on approximating the coefficient tensor $\matr C$ as sum of product of one-dimensional tensors.\cite{Tensor2009kolda} 
In contrast to MPSs and TTNSs, these tensors are nonorthogonal and the CP ansatz typically contains many redundancies. Nevertheless, DMRG-like sweep-based algorithms have been developed for the standard CP ansatz and TTNS-like generalizations,~\cite{Calculating2014leclerc,Comparison2017leclerc,Using2018thomas,kallullathilComputingVibrationalEnergy2021,kallullathilComputingVibrationalEnergy2023}
and the CP decomposition is very useful for approximating high-dimensional potential energy surfaces for molecular quantum dynamics.\cite{Transforming2017schroder,Transforming2020schroder}

Importantly for this Perspective, states can be viewed as vectors and operators as matrices represented in the tensor network format. Numerical methods for linear eigenvalue problems can therefore be formulated within a tensor network framework while benefiting from compact representations. Compressions are realized via the truncation of the vector and matrix bond dimensions (\autoref{fig:tns_intro}(b)) and matrix-vector operations can be performed as illustrated in \autoref{fig:tns_intro}(d), and through variational DMRG-like sweep-based approaches. This advantage comes with the cost of introducing nonlinearity and potential errors caused by these bond dimension truncations, an issue that we will discuss throughout the Perspective.

\section{Landscape of TNS algorithms to target excited states} \label{sec:methods}
Different techniques that target and optimize excited states with tensor networks have emerged over the past three decades. In this Section, we provide a non-exhaustive review of these methods and divide them into two main approaches: (a)  modification of the variational ground-state DMRG procedure, and (b) adaptation of matrix-vector eigensolvers to compressed tensor representations.
We emphasize again that we focus on algorithms that target excited states directly. 
As discussed in \autoref{sec:intro},
these methods have been applied in several fields such as condensed matter physics, electronic structure and vibrational spectra. Although cross-fertilization between these fields has occurred, some methods developed for one class of systems such as condensed matter Hamiltonians are not always transferable to molecular applications since the density and structure of excited-state spectra can differ significantly. 
\subsection{Variational and sweep-based approaches}

\paragraph{Local excited-state targeting and state following in DMRG}
\label{par:local_targeting}

The most direct approach to targeting excited states with TNSs consists of modifying the ground-state DMRG procedure by selecting an excited state in the local eigensolver scheme. The initial DMRG variational framework and the original sweep procedure are thus retained. For electronic excitations, Dorando et al.~\cite{Targeted2007dorando} combined DMRG with the harmonic Davidson algorithm designed to target an interior state near a chosen energy. To follow the targeted state during the sweep, criteria include the selection of the local state with maximum overlap with the current MPS approximation, as discussed by Hu and Chan,~\cite{ExcitedState2015hu}
Devakul et al.,~\cite{Obtaining2017devakul}
and Khemani et al.,~\cite{Obtaining2016khemani} who applied this to highly excited states with low entanglement in many-body localized systems. Alternatively, selecting the local eigenvalue closest to the current MPS energy for condensed matter systems was proposed by Yu et al.~\cite{Finding2017yu}
For molecular quantum dynamics, Meyer et al.~\cite{Calculation2006meyer} generalized MCTDH imaginary time propagation by combining Davidson diagonalization of the root node with imaginary time propagation of the remaining basis states.
They obtained excited states by following an initial guess with the same excitation pattern.
Wang~\cite{Iterative2014wang} extended this to ML-MCTDH and computed low-lying excited states of a spin-boson model. %

Interestingly, Chepiga and Mila~\cite{Excitation2017chepiga} showed that low-energy excitations of spin chains can be extracted from the eigenvalues of local effective Hamiltonians during ground-state DMRG sweeps, without explicit excited-state optimization. More recently, Cocchiarella et al.~\cite{Excited2026cocchiarella} explained why this approach can accurately describe low-lying excited states in one-dimensional critical systems, showing that the truncated singular value basis of the ground state can also represent low-lying excited states. However, these last two observations represent extraction approaches, not a direct optimization algorithm, and they are not necessarily transferrable to other systems. 

Overall, the advantage of local targeting methods is that they require only minor modifications to the DMRG algorithm.
In our experience, however, these approaches suffer from convergence difficulties for all but the lowest energy states.
One intrinsic challenge is that excited states are by definition saddle points in the variational energy functional, rather than a minimum as for the ground state, which renders robust convergence difficult. 
The identity of the targeted local state can also change during a sweep, a phenomenon known as state (or root) flipping. 
This is especially problematic in the presence of small energy gaps or a high density of states. 
With our TTNS framework,~\cite{larssonComputingVibrationalEigenstates2019,larssonAccurateFullDimensionalComputations2026}
we observed that even the local excited-state eigensolver such as harmonic Davidson fails to converge for high-energy regions of the Zundel ion because of the very high density of states.
Even when such states can be targeted successfully, such as targeting different electronic excitations in vibronic systems,
we noticed divergence to different, low-lying eigenstates during the sweep.

\paragraph{State averaging}
An alternative to state targeting is to optimize the lowest $N$ states simultaneously using state averaging. One single TNS then describes the $N$ states, which leads to an additional ``physical'' dangling bond that describes the state index, cf.~the red dashed bond in \autoref{fig:tns_intro}(e).
State orthogonality is then rigorously achieved, and the collective optimization of $N$ states reduces state flipping and  leads to rigorous bounds.\cite{Energy1982hendekovic}
State averaging is actually already discussed in 
one of the original DMRG papers for condensed matter physics by White.\cite{Densitymatrix1993white} %

For excited vibrational states,
in 2008, Manthe introduced state-averaged MCTDH.\cite{State2008manthe} %
Similarly, Doriol et al.~generalized MCTDH improved relaxation to state averaging, 
which they used for computing approximately 80 vibrational eigenstates of fluoroform.\cite{Computation2008doriol}
In the same year,  Ghosh et al.~\cite{Orbital2008ghosh} implemented orbital optimization for multiple excited electronic states within DMRG-CASSCF, following the standard state-averaged CASSCF philosophy.

State averaging has also been combined with optimization techniques that differ from classical DMRG and imaginary-time MCTDH propagation.
Particularly, Dorando et al.~\cite{Targeted2007dorando} targeted electronic excitations by combining state averaging with the harmonic Davidson algorithm to average over nearby excited states only.
In a similar fashion, Larsson~\cite{larssonComputingVibrationalEigenstates2019} discussed a combination of state averaging with state shifting (see below) to accelerate vibrational TTNS-DMRG convergence.
Hoppe and Manthe~\cite{Eigenstate2024hoppe} introduced a sweep-based %
state-averaged ML-MCTDH optimization with Lanczos eigensolvers. They used the block Lanczos method to compute the lowest states at the root node and Lanczos propagations to optimize the SPFs at lower tensors. They applied this method to compute vibrational spectra of \ce{CH3} and acetonitrile and reported faster convergence than conventional MCTDH state averaging.

Overall, the advantages of state averaging stem from the simultaneous computation of several states and the improved robustness against state flipping. However, 
describing multiple states by one single TNS increases  the required bond dimension, particularly for states with different physical character. 
In addition, the orthogonalization/canonicalization needed in the DMRG method requires moving the state index shown in \autoref{fig:tns_intro}(e) from one tensor to another,~\cite{TimeStep2017ronca,larssonComputingVibrationalEigenstates2019}
which requires an additional SVD-based truncation. While this is a controllable approximation, it  leads to an additional error that  
ML-MCTDH and related gradient-based algorithms\cite{Accurate2024li} that do not change the orthogonality center do not suffer from. However, such methods converge more slowly than the DMRG.\cite{larssonComputingVibrationalEigenstates2019}

\begin{figure}[!htb]
    \centering
    \includegraphics[width=1.0\columnwidth]{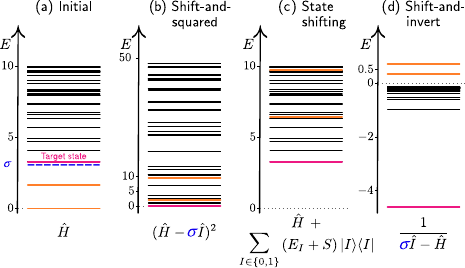}
    \caption{Illustrations of spectral transformations that move the targeted eigenstate (pink) to the ground state of a transformed Hamiltonian.  
    (a) Initial spectrum of the arbitrary Hamiltonian $\hat H$. The targeted state is close to an energy target $\sigma$ (dashed blue line). Two states are below the targeted state (orange). 
    (b) Shift-and-squared spectrum, $(\hat H-\sigma \hat I)^2$, which can lead to a significant increase in spectral range.
    (c) State-shifting the two states with lowest energy (\autoref{eq:state_shifting}).
    (d) Shift-and-invert transformation, $(\sigma \hat I - \hat H)^{-1}$.}
    \label{fig:spectral_transfo}
\end{figure}

\paragraph{Shift-and-squared spectrum}
\label{par:shift-squared}
Instead of targeting an excited state, a powerful alternative is to transform the Hamiltonian such that the targeted interior eigenstate becomes an exterior one that can be optimized more easily.\cite{Bound1990neuhauser, Variational2009matyus}
Examples of such spectral transformations are shown in  \autoref{fig:spectral_transfo}.

We first consider the shift-and-squared Hamiltonian, $(\hat H-\sigma \hat I)^2$ shown in \autoref{fig:spectral_transfo}(b),  which turns the state with energy close to $\sigma$ into a ground state.\cite{Solving1994wang} 
Mach~\cite{Computing2013mach} also investigated the shift-and-squared Hamiltonian and preconditioned inverse iteration in MPS format, demonstrating their approach to interior eigenvalue problems for a discretized 2D Laplace operator. 
Baiardi et al.~\cite{Optimization2019baiardi} used this to compute excited vibrational states of ethylene and the protonated sarcosine-glycine dipeptide cation. 
Challenges remain concerning the shift-and-squared transformation. As highlighted in \autoref{fig:spectral_transfo}(b), although the targeted state close to $\sigma$ becomes the ground state of the transformed operator, the spectral range and thus the condition number increases, and the energy gaps near the ground state decrease. Therefore, states that were originally close to the targeted state can become nearly degenerate after squaring the Hamiltonian, increasing the risk of state flipping during optimization. Although Baiardi et al.~\cite{Optimization2019baiardi} reported the robustness of the shifted-and-squared transformation, they also highlighted the high numerical cost of representing or applying $\hat H^2$ for their studied systems. Taking acetonitrile as example, a force field Hamiltonian consists of 323 terms, and $\hat H^2$ leads to a prohibitively large number of 104,329 terms.\cite{larssonComputingVibrationalEigenstates2019} Although simplifications and numerical compressions help reduce the number of terms, the main numerical issue remains. This technique is therefore only suited for systems with simple Hamiltonians.

\paragraph{State-shifting approach} 
Another powerful approach is the state-shifting procedure.\cite{Iterative1973shavitt} For the set of previously computed states $\{\ket{i}\}$ with energies $\{E_i\}$, a penalty term is added to the Hamiltonian $\hat H$, giving
\begin{equation}
    \hat H \rightarrow \hat H + \sum_{I \in \{i\}} (E_I +S)\ket{I}\bra{I},
    \label{eq:state_shifting}
\end{equation} where $S$ is chosen large to shift all previously computed states above the next state (\autoref{fig:spectral_transfo}(c)). A standard DMRG optimization can then be performed with the shifted Hamiltonian to obtain the next eigenstate. Wouters et al.~\cite{CheMPS22014wouters} used this for electronic excitations, and we extensively used this to compute thousands of vibrational and vibronic states,~\cite{larssonComputingVibrationalEigenstates2019,larssonAccurateFullDimensionalComputations2026} which includes applications to the Zundel\cite{larssonStateresolvedInfraredSpectrum2022} 
and Eigen ions\cite{ranoComputingExcitedEigenstates2025}, and vibronic states of \ce{NO3}.\cite{larsson2500VibronicEigenstates2024}
If a too small bond dimension is used or if the states are not fully converged, the computed states can exhibit small nonorthogonality errors.
To avoid these errors and to improve the accuracy, we proposed to 
treat the already computed TNS as a nonorthogonal basis and solving the generalized eigenvalue problem in the subspace of the computed TNSs.\cite{larssonBenchmarkingVibrationalSpectra2025,larssonAccurateFullDimensionalComputations2026}
This significantly improves the accuracy at a negligible numerical cost.
The resulting eigenstates are then linear combinations of multiple TNSs.
This orthogonalization enabled us to truly push the number of accurate eigenstates with 5000 calculated vibrational states for acetonitrile with an estimated error below $\unit[0.0007]{\icm}$.\cite{larssonBenchmarkingVibrationalSpectra2025} 
Compared to previous work using different methods, this increased the number of computed states by up to a factor of five while simultaneously boosting their energy accuracy by more than a factor of 140. The diagonalization of the calculated TNS subspace has proven to be very useful, allowing the error to be reduced from $\unit[\sim 10^{-2}]{\icm}$ to $\unit[\sim 10^{-4}]{\icm}$ after TNS orthogonalization.
The drawback of the state-shifting approach is that
high-energy states require a large number of DMRG sweeps before converging and that 
\emph{all} states up to a target energy need to be computed. While this renders computing highly excited states such as \ce{OH}-stretches in larger molecules prohibitively expensive, the method still allowed us to compute, e.g., all  2500 states up to the bend excitations in the 15-dimensional Zundel ion. For such medium-sized molecules, the method is orders of magnitudes faster than other excited-state methods and can be applied in a black-box fashion.

\subsection{Global matrix-vector algebra approaches} 

Most of the methods discussed so far relied on adaptations of the DMRG algorithm to target excited states. Given that the DMRG is a ground state method, such adaptations are limited.
In the following, we discuss alternatives based on global eigensolvers that give up direct use of the DMRG and instead view the TNS as a vector and the Hamiltonian as a matrix. Conventional iterative eigensolvers for excited states can then be adapted to TNSs.
The main difficulty of such an adaptation is that operations such as matrix-vector multiplications and vector additions can increase the bond dimensions, requiring truncations to mitigate the computational cost. Linear algebra operations become therefore {approximate}, which affects the accuracy and convergence behavior of the eigensolvers. A careful control of truncation errors, convergence and orthogonalization criteria is thus crucial. In many cases, this requires modifications to conventional eigensolvers.

To target excited states, a powerful matrix-vector algebra strategy is to construct subspaces, from which eigenstates can be extracted through Rayleigh-Ritz diagonalization, i.e., the Hamiltonian is projected onto the small constructed subspace and the corresponding matrix is then diagonalized. Methods discussed below, including Davidson, Lanczos, and FEAST, differ mainly in how they construct these subspaces but share the same underlying philosophy. Here we focus on how these algorithms are combined with a tensor network representation. 

 \paragraph{Polynomial filtering}
By repeatedly applying $\hat H$ to a TNS, polynomials of the Hamiltonian can be constructed and used to represent filter functions. Due to their favorable interpolation properties, Chebyshev polynomials are particularly well-suited for this purpose.\cite{Accurate1984tal-ezer,Bound1990neuhauser} 
This enables the targeting of an interior eigenstate or an entire energy window using suitably chosen filters, provided that a prior estimate of the spectral range is known. In the TNS format, however, the repeated MPO-MPS applications (or applications of related TNS forms) can cause the bond dimensions to grow significantly, requiring truncations that introduce potential numerical error. These truncations can break the exact Chebyshev recurrence, which makes the MPO-MPS application and compression nontrivial. %
A Chebyshev approach with MPS was introduced in condensed matter physics by Holzner et al.~\cite{Chebyshev2011holzner} for calculating spectral functions through polynomial expansions of the Hamiltonian without computation of discrete excited eigenstate. 
Jiang et al. extended this by constructing an orthonormal basis from Chebyshev MPSs using canonical orthogonalization followed by Ritz diagonalization, allowing in principle excited eigenstates to be calculated.\cite{Chebyshev2021jiang}
This technique was illustrated with the computation of spectra of spin and hydrogen chains, revealing its applicability to electronic structure and its advantages when targeting low-lying excited states in regions with sparse state density. However, it remains to be seen whether this particular approach can be used to accurately retrieve excited states.
Chebyshev filtering and repeated application of a shifted $\hat H$ were adapted to low-rank CP representations by Leclerc et al.~\cite{Comparison2017leclerc} and applied to calculate the low-lying vibrational states of acetonitrile, with a performance comparable to the block Davidson method discussed in the next paragraph.

\paragraph{Davidson algorithms}
Leclerc et al.~\cite{Comparison2017leclerc} 
adapted the block Davidson algorithm\cite{Iterative1975davidson,Liu1978}
to low-rank CP representations by using preconditioned residuals to expand the search of the subspace, together with compressions to control the CP rank growth.
This method was applied to low-lying vibrational states of acetonitrile. The main limitations concern the level of accuracy of the tensor operations at truncated ranks, and the construction of suitable preconditioners. To our experience, constructing efficient preconditioners in TNS form  for complex vibrational problems can be very difficult.
Rakhuba and Oseledets extended the Jacobi-Davidson algorithm to a fixed-rank matrix decomposition of the eigenvector, which can be viewed as a precursor to MPSs.\cite{JacobiDavidson2018rakhuba}
The Jacobi-Davidson algorithm extends the Davidson scheme with a correction equation, providing a better search direction and generalizing the Davidson scheme to matrices that are not diagonally dominant. 
The authors reformulated the correction equation within the tangent space and adapted the iterative optimization to the low-rank matrix representation. This technique goes beyond a direct low-rank implementation of conventional Jacobi-Davidson but has not been extended to general MPS representations.

\paragraph{Lanczos algorithm}
\label{par:lanczos_basic}
The Lanczos algorithm constructs a Krylov subspace from repeated matrix-vector products.\cite{Iteration1950lanczos}
The resulting orthogonal Lanczos vectors lead to a three-term recurrence relation and a tridiagonal projected Hamiltonian matrix that is then diagonalized. 
This converges extremal and well-separated eigenvalues, and a block extension allows one to obtain degenerate states.\cite{Block1977golub} 
In condensed matter physics, 
the Lanczos eigensolver has also been widely combined with TNS methods to compute correlation functions and spectra.\cite{Densitymatrix1995hallberg,Adaptive2011dargel,Lanczos2012dargel,TangentSpace2026kovalska}
Similar to the standard matrix-vector-based Lanczos with a large Krylov space,~\cite{Computational1972paige,Analysis1984simon}
for TNSs, the bond dimension truncation leads to nonorthogonality and convergence problems.\cite{ranoComputingExcitedEigenstates2025,dektorInexactSubspaceProjection2026} 
To mitigate these convergence issues,  
Recently, Wang et al.~\cite{Accurate2026wangb} introduced a modified thick-restart block Lanczos scheme, which retains multiple Ritz vectors and their individual residuals at each restart. Combined with the shift-and-invert transformation discussed below, the method was used to target six interior excited states of a spin-chain benchmark but has not yet been tested for high-lying states or dense spectral regions.

\paragraph{Lanczos with MCTDH wavefunctions} 
\label{paragraph:lanczos}
Manthe and Matzkies~\cite{Iterative1996manthe} adapted a Lanczos-type iterative diagonalization with MCTDH wavefunctions as vectors. The authors modified the Lanczos algorithm to handle Krylov vectors with different renormalized tensor network bases (single-particle functions).  Wodraszka and Manthe~\cite{Multiconfigurational2012wodraszka} also developed block-Lanczos-type diagonalization using state-averaged MCTDH wavepackets, and illustrated the method on vibrational states of multiwell systems, followed by an extension to rovibrational eigenstates.\cite{Iterative2013wodraszka}  

\paragraph{Shift-and-invert transformation}
\label{par:si_trafo}
A powerful spectral transformation is the  shift-and-invert form $(\sigma \hat I - \hat H)^{-1}$. This turns the eigenstate close to $\sigma$ into the ground state, but with large separation from the remaining states and without a large increase of the spectral range, provided $\sigma$ is not identical to an eigenenergy, as illustrated in \autoref{fig:spectral_transfo}(d).
Using $(\hat H - \sigma \hat I)^{-1}$ changes the sign of the spectrum and works equally well.
In practice, an explicit operator inversion is not feasible and TNS methods based on this transformation require solving the linear equation
\begin{equation}
(\sigma \hat I-\hat H)\ket{\Psi}\approx\ket{\Phi}.
\label{eq:linSys}
\end{equation}
However, approximately solving this shifted linear system at a fixed bond dimension $D$ using DMRG-like sweeps can be challenging and does not always converge. Since the shift-and-invert Hamiltonian is generally not positive definite, a sweep-based minimization procedure for positive-definite operators cannot be applied directly.\cite{Solution2012oseledets} One possibility is to solve this linear equation using a normal equation, which involves the application of the shift-and-square Hamiltonian $(\hat H - \sigma \hat I )^2$, with the same difficulties as those mentioned in \autoref{par:shift-squared}. Alternatively, it is possible to directly project the linear equation onto the local tensor subspace, leading to the same working equations as when solving a functional for the positive definite case.\cite{Dynamical2002jeckelmann,TimeStep2017ronca,baiardiExcitedStateDMRGMade2022} Although its convergence is not yet fully understood mathematically, this approach has been shown to work when the initial guess is sufficiently close to the solution, as discussed by Rakhuba and Oseledets~\cite{Calculating2016rakhuba} (further discussed in \autoref{par:LOBPCG}) and demonstrated in our work for inexact optimizations.\cite{ranoComputingExcitedEigenstates2025}
While divergence can still occur, a small, fixed number of sweeps typically gives reasonably good solutions.

Yu et al.~\cite{Finding2017yu} computed excited states of spin chains 
using power iterations by  repeatedly applying $(\sigma \hat I - \hat H)^{-1}$ to an MPS. 
In this case, they solved the normal equations. 
Baiardi et al.~\cite{Optimization2019baiardi} investigated the shift-and-invert transformation without solving the normal equations and applied it to vibrations in ethylene and a protonated dipeptide. The authors found that although this approach is particularly efficient for low-lying excited states, it becomes unstable in regions with a high density of states. %
The following methods discuss more powerful subspace methods based on the shift-and-invert transformation. A central feature to all of them is that \autoref{eq:linSys} is only solved approximately.

\paragraph{Multiple-Shift Block Inverse Iteration eigensolver}
The canonical polyadic multiple-shift block inverse iteration (CP-MSBII) eigensolver was introduced by Kallullathil and Carrington~\cite{kallullathilComputingVibrationalEnergy2021} and applies several filters $(\hat H-\sigma_v \hat I)^{-P}$ across an energy window designed to target multiple eigenstates close to the energies $\sigma_v$. 
Using a DMRG-like algorithm, the authors approximately solved shifted linear systems \autoref{eq:linSys} at fixed CP-rank, avoiding CP-rank reduction. The authors then use the final filtered vectors obtained from different shifts and powers $P$ %
as nonorthogonal basis and use them to solve a  generalized eigenproblem.
The authors illustrated their method for two vibrational systems. 
Notably, they found that using only a single sweep to solve \autoref{eq:linSys} but a large number of powers $P$ works well.  
The same authors presented a hierarchical version\cite{kallullathilComputingVibrationalEnergy2023} that introduces a contraction tree. They successfully solved lower-dimensional eigenproblems to construct contracted bases while reducing the CP-rank required in each subproblem. %
A potential problem is the choice of used parameters, which include  the fixed CP-rank, the distribution of targeted shifts $\sigma_v$, the used powers $P$, and the block sizes.

\paragraph{Manifold-preconditioned LOBPCG and shift-and-invert transformation} 
\label{par:LOBPCG}
To compute vibrational spectra, 
Rakhuba and Oseledets adapted two eigensolvers to MPS representations,~\cite{Calculating2016rakhuba} namely the locally optimal block preconditioned conjugate gradient (LOBPCG)~\cite{Optimal2001knyazev} 
and a simultaneous shift-and-invert transformation. Recently, Sun et al.~provided a TTNS implementation.\cite{Tree2026sun} 
The principle of LOBPCG is to construct a small search subspace from the current eigenvector approximations, preconditioned residuals, and previous search directions, followed by a Rayleigh-Ritz diagonalization. 
LOBPCG is therefore similar to the Davidson  method, but it maintains a compact search subspace of limited size instead of expanding it between restarts. The authors' key contribution concerns the manifold preconditioning in LOBPCG. Preconditioned residuals are obtained by approximately solving shifted linear systems using a few DMRG sweeps at constrained MPS bond dimension, without requiring fully converged linear solves. Block LOBPCG first provides low-lying eigenstates approximated with small bond dimensions. These states and their energies are then used as initial guesses and educated shifts for manifold-projected simultaneous inverse iteration. Further DMRG sweeps at larger bond dimension are then performed for higher accuracy. This method was applied to 64-dimensional coupled oscillators and to the lowest 84 vibrational states of acetonitrile, reaching sub-wavenumber accuracy after inverse-iteration refinement. The challenges associated with this method include the truncations of the bond dimension and the choice of preconditioner, the latter being related to the numerical difficulties in solving the linear systems of equations, as discussed in \autoref{par:si_trafo}. 
Furthermore, the applicability of the method to higher-energy states and in regions with a greater density of states has not yet been demonstrated.

\paragraph{Inexact shift-and-invert Lanczos eigensolver} 
\label{par:inexact_lanczos}
To reach higher portions of the spectrum, spectral transformations can be combined with the Lanczos algorithm.\cite{Templates2000bai} 
However, the exact application of the shift-and-invert operator $(\sigma \hat  I- \hat H)^{-1}$ is expensive because the shifted linear systems must be solved very accurately, which can require large bond dimensions. For direct-product bases,  Huang, Poirier, and Carrington~\cite{New2000huang,poirierPreconditionedInexactSpectral2002} suggested a paradigm shift, namely to solve the linear system, \autoref{eq:linSys}, approximately or inexactly for direct-product basis sets. %
Recently, we have adapted this procedure to vibrational TTNSs (named here TTNS inexact Lanczos).\cite{ranoComputingExcitedEigenstates2025} 
The inexact solution of \autoref{eq:linSys} leads to approximate Lanczos vectors that are nonorthogonal, breaks the three-term recurrence relation, and leads to a non-tridiagonal, dense projected Hamiltonian matrix. Despite these approximations, we showed that accurate eigenvalues and eigenvectors can still be obtained. %
As discussed in \autoref{par:lanczos_basic},
near-linear dependencies arising in the Krylov space construction lead to poor eigenvalue convergence.
To improve convergence, in our work, we performed an approximate Gram-Schmidt orthogonalization to reduce nonorthogonality of the inexact Krylov vectors while avoiding the growth of the bond dimension  that is required for exact orthogonalization.
The resulting generalized eigenvalue problem is then well-conditioned.
To simultaneously target nearly degenerate states, we implemented a block inexact Lanczos version and combined this with the state shifting approach from \lit{larssonComputingVibrationalEigenstates2019}.

A common problem is to not only to find a few states close to a target energy but rather to find all states in a given energy window. 
We dealt with this by proposing an adaptive, stepwise multi-shift inexact Lanczos scheme.\cite{ranoComputingExcitedEigenstates2025}
The first step of this scheme is a discovery phase, where we performed successive shift-and-invert inexact Lanczos optimizations with small bond dimensions. Starting at the lower bound of the energy interval, we progressively updated the shift using approximate Ritz states that are not yet converged. We identified new states based on overlap and residuals. To avoid rediscovering states, we state-shifted previously computed states close to the target energy (so not all states need to be shifted).
We repeated this for a given shift with different initial guesses in different symmetry sectors until no additional states can be found. 
While this discovery phase includes multiple, potentially redundant Lanczos optimizations, the small bond dimensions render each optimization very fast. However, we have not yet automated this labor-intensive approach.
Once all states in the target energy window are identified, we carried out a state refinement, where we increased the bond dimension and 
used the block inexact Lanczos eigensolver for close-lying states, which improved the convergence of the eigenpairs and helped better resolve near-degeneracies. We repeated the refinement by gradually increasing the bond dimension.  
We will discuss examples of the TTNS inexact Lanczos method in \autoref{sec:examples} for vibrational, vibronic, and electronic systems.

\paragraph{Contour eigensolvers, FEAST}
\label{par:FEAST}
Contour-integral eigensolvers are another technique to construct spectral subspaces within a selected energy window. Many of these methods integrate shifted inverse operators $(z \hat I-\hat H)^{-1}$ along a contour in the complex plane,~\cite{Relationships2016imakura,Contour2023brennan} making them closely related to rational spectral filtering and shift-and-invert approaches.\cite{Rational1984ruhe} 
For instance, Polizzi~\cite{Densitymatrixbased2009polizzi} introduced the FEAST algorithm, which was followed by  a numerical analysis provided by Tang and Polizzi.\cite{FEAST2014petertang}
FEAST targets all eigenstates within a given energy window using the spectral projector 
\begin{equation}
\hat P_{\mathcal I} = \frac{1}{2\pi \ii} \oint_\Gamma (z\hat I-\hat H)^{-1} \dd z.
\label{eq:feast_projector}
\end{equation}
$\hat P_{\mathcal I}$ is then applied to 
$M$ initial guesses $\{\ket{y_m}\}$, with $M$ being at least the number of eigenstates in the chosen energy window, giving
\begin{equation}
\ket{Q_m} =\frac{1}{2\pi \ii}\oint_{\Gamma}
(z \hat I-\hat H)^{-1}\ket{y_m} \dd z.
\end{equation}
FEAST approximates this contour integral by an $N_q$-point numerical quadrature, 
\begin{equation}
\ket{Q_m} \approx \sum_{k=1}^{N_q} \underbrace{\omega_k (z_k \hat I-\hat H)^{-1}\ket{y_m}}_{\ket{q_{mk}}},
\label{eq:summation_FEAST}
\end{equation}
which defines a rational filter through the complex poles $z_k$ and weights $\omega_k$.
Applying this filter requires solving $N_q\cdot M$ independent shifted linear systems $(z_k \hat I-\hat H)\ket{q_{mk}}= \omega_k \ket{y_m}$. Therefore, no explicit powers of $\hat H$ are required, making it embarrassingly parallel. After constructing the filtered subspace $\{\ket{Q_m}\}$ of size $M$, a Rayleigh-Ritz diagonalization is then performed. 
Filtering and subspace diagonalization are repeated until convergence.

The advantages of FEAST come naturally from the energy window used in the method, avoiding the need for precise individual energy guesses or state tracking procedures. However, the number of states within the chosen energy window must be known or a reasonably guessed number must be provided that has to be refined iteratively.
FEAST is naturally block-based and highly parallel, since the contour points $z_k$ correspond to independent shifted linear systems. Similar contour-integral eigensolvers have been extended to nonlinear eigenvalue problems by Van Barel and Kravanja,~\cite{Nonlinear2016vanbarel} and, for FEAST, by  Gavin et al.~\cite{FEAST2018gavin} 
Further developments by Brenneck and Polizzi~\cite{Iterative2020brenneck} and Brennan et al.~\cite{Contour2023brennan} introduced alternative contour-based formulations and connections with rational interpolation for the nonlinear eigenvalue problem.  

The combination of FEAST with MPSs, dubbed DMRG-FEAST, was introduced by Baiardi et al.~\cite{baiardiExcitedStateDMRGMade2022}, who applied it to vibrational systems such as ethylene and uracil, followed by Glaser et al.~\cite{glaserFlexibleDMRGBasedFramework2023} who applied DMRG-FEAST to methyloxirane.
Importantly, as all methods based on the shift-and-invert transformation, DMRG-FEAST requires solving the linear systems approximately, and, similar to other methods such as inexact Lanczos and LOBPCG, the authors of DMRG-FEAST used a fixed number of sweeps without checking its convergence.
Furthermore, dense spectral regions can significantly increase computational and memory costs by requiring larger search subspaces. %

In addition to the approximate solution of the linear systems in \autoref{eq:summation_FEAST}, which makes DMRG-FEAST an intrinsic approximation to standard matrix-vector-based FEAST, 
the summation of TNSs in \autoref{eq:summation_FEAST} cannot be done exactly if a fixed bond dimension is used. 
Hence,
Baiardi et al.~\cite{baiardiExcitedStateDMRGMade2022} 
avoided the summation and instead stored all $N_q\cdot M$  MPSs
$\ket{q_{mk}}$, and then evaluated the following double sum to initialize the overlap and Hamiltonian matrices of size $M\times M$ for the Rayleigh-Ritz diagonalization,
\begin{alignat}{2}
 S_{mn} &= \braket{Q_m}{Q_n}
 &{}={}& \sum_{k}^{N_q} \sum_{l}^{N_q}\braket{q_{mk}}{q_{nl}},\\
 H_{mn} &= \matrixe{Q_m}{\hat H}{Q_n}
 &{}={}& \sum_{k}^{N_q} \sum_{l}^{N_q}\matrixe{q_{mk}}{\hat H}{q_{nl}}.
\end{alignat}
In this Perspective, we explore two different variants  that avoid the explicit double summation. We will test them for TTNSs in  
\autoref{par:appl_vibronic}.
The first variant, dubbed here ``fitted sums'',
avoids storing all $N_q\cdot M$  TNSs $\ket{q_{mk}}$ and instead variationally fits
$\sum_{k=1}^{N_q} \ket{q_{mk}}$ in \autoref{eq:summation_FEAST} to obtain approximate   $\ket{Q_m}$.
The second variant, dubbed here ``expanded space'', exploits the additional variational flexibility of the individual $\ket{q_{mk}}$ and performs the Rayleigh-Ritz diagonalization directly in this subspace, $\operatorname{span}\{\ket{q_{mk}}\}$, of size $N_q \cdot M$. 
In practice, due to potential redundancies, the effective size of the space might be smaller.  
This variant gives up the projector motivation of FEAST, which, however, is already only approximately fulfilled due to the approximate solution of the shift-and-invert systems. 
In our current implementation, we use all $N_q \cdot M$ eigenstates at each iteration, leading to eigenstates lying outside the targeted energy interval and an increased basis size during each FEAST iteration.
However, the obtained eigenstates could also be truncated to the targeted energy interval.
\section{Examples}
\label{sec:examples}

To highlight the generality of TNS methods for excited states, in this Section we show computations of excited eigenstates for three different types of systems: (1) vibrational, (2) vibronic, and (3) electronic. We have previously reviewed our state-shifting TTNS-DMRG method,~\cite{larssonAccurateFullDimensionalComputations2026} which we used to accurately compute 1000 to 5000 states for a variety of challenging systems, ranging from vibrational force fields to vibronic problems and the 33-dimensional fluxional Eigen ion, \ce{H3O+(H2O)3}.\cite{larssonStateresolvedInfraredSpectrum2022,larsson2500VibronicEigenstates2024,larssonBenchmarkingVibrationalSpectra2025,ranoComputingExcitedEigenstates2025} Hence, we here focus on directly targeting states close to a given energy using the inexact Lanczos method. For the vibronic case, we also compare the TTNS inexact Lanczos method with the TTNS-FEAST method and new modifications of FEAST. Throughout, the displayed Lanczos and FEAST energies are the eigenvalues of the Hamiltonian represented in the corresponding TTNS subspaces. The associated energies then correspond to eigenstates that are linear combinations of TTNSs.
All the excited state targeting examples in this Section are carried out with the same TTNS inexact Lanczos/FEAST interface.\cite{GitHubEigensolverLarsson}
Particularly, we use the same eigensolver interface for the vibrational/vibronic and for the electronic problems, requiring only different interfaces to the respective vibrational and electronic structure TNS codes.  

\subsection{Vibrational excited states}
\begin{figure}[!ht]
    \centering
\hspace*{-0.25cm}    \includegraphics[width=1.0\linewidth]{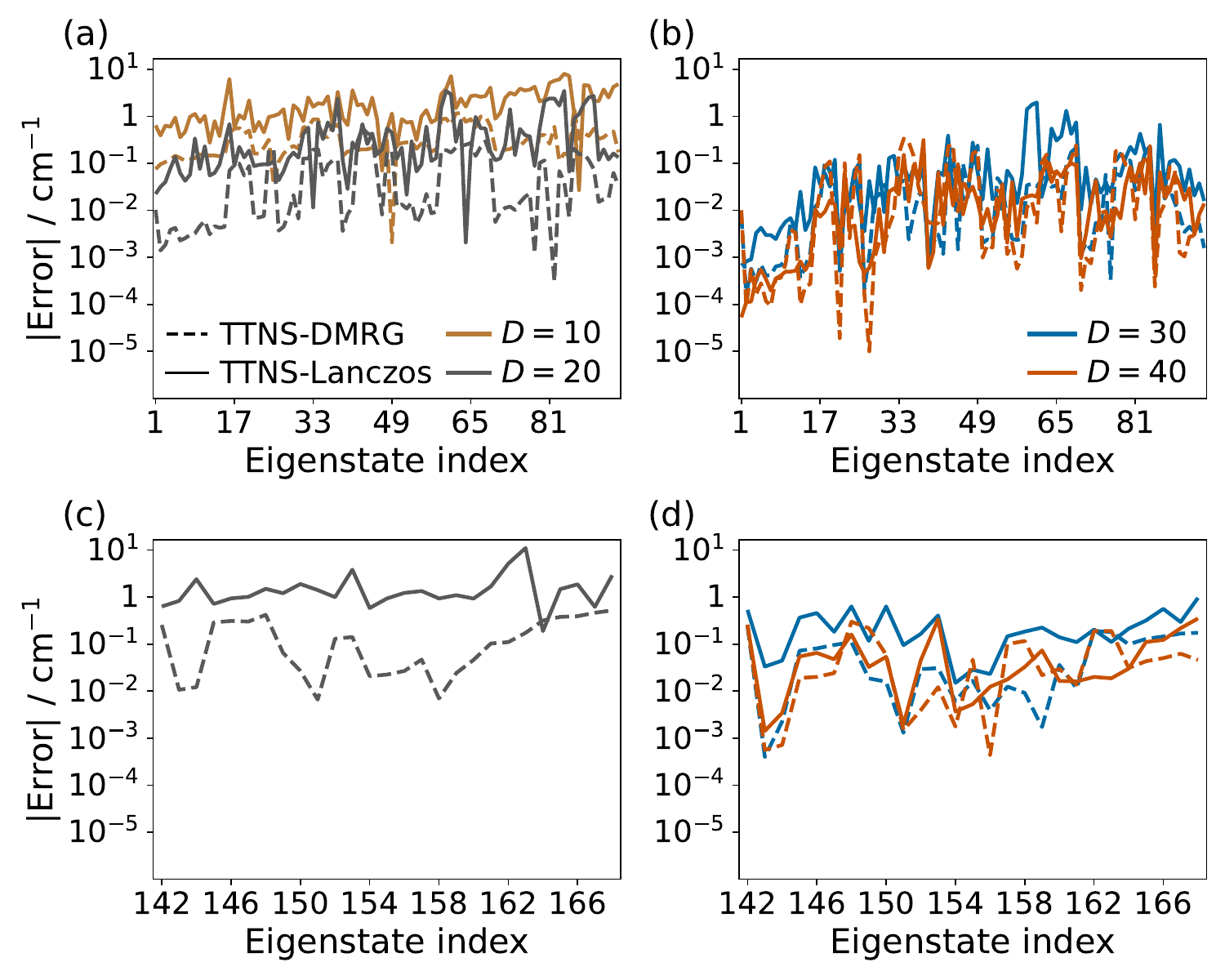}
    \caption{Benchmarking the TTNS inexact Lanczos method against state-shifting TTNS-DMRG references for \ce{CH3CN} for the first 95 states (a,b) and for the high-lying states 142 to 168 (c,d). 
    Dashed lines are DMRG reference errors for the same bond dimension and straight lines are the inexact Lanczos results. Plots based on data taken from \lit{ranoComputingExcitedEigenstates2025}.}
    \label{fig:results_CH3CN}
\end{figure}

Previous work from our group demonstrated the applicability of inexact Lanczos to several vibrational systems,~\cite{ranoComputingExcitedEigenstates2025} 
which we benchmarked against high-accuracy state-shifting TTNS-DMRG computations.\cite{larssonStateresolvedInfraredSpectrum2022,larssonBenchmarkingVibrationalSpectra2025}  %
The TTNS inexact Lanczos simulations made use of an inexpensive initial guess that, inspired by local excited-state targeting (\autoref{par:local_targeting}),
is based on a ground state DMRG sweep that we aborted once the energy comes close to the target energy. At the TTNS tensor we aborted the sweep, we then computed an excited state of the renormalized Hamiltonian
that is close to the target energy $\sigma$. 
We found this guess to be an effective start for our Lanczos optimizations.
We demonstrated our procedure to target all states in a given energy window from \autoref{par:inexact_lanczos} for a quartic force field of acetonitrile \ce{CH_3CN},~\cite{Calculations2005begue,Using2011avila} which is a common benchmark system.\cite{larssonBenchmarkingVibrationalSpectra2025} 
With this procedure, we retrieved all 122 states across two energy regions: 95 low-energy states up to $\unit[2346]{\icm}$ 
and 27 states between $2572$ and $\unit[2778]{\icm}$. %
Energy errors for these states are compared against state-shifting TTNS-DMRG references \cite{larssonBenchmarkingVibrationalSpectra2025} in \autoref{fig:results_CH3CN}.
Aside from the discovery phase of the eigenstate targeting procedure, which aims at quickly finding all states in an approximate manner and which is shown in \autoref{fig:results_CH3CN}(a) for $D=10$ and \autoref{fig:results_CH3CN}(c), all obtained energy errors are comparable to the reference TTNS-DMRG computations.  
For the largest used $D=40$ shown in \autoref{fig:results_CH3CN}(d) as red curves, we obtained a  mean error of less than $\unit[0.1]{\icm}$ for both state-shifting TTNS-DMRG (red dashes) and inexact Lanczos (red lines). 
As with all TNS methods based on the approximate shift-and-invert Hamiltonian, however, we found it crucial to optimize the numerical convergence parameters such as maximum number of sweeps to solve the linear system, \autoref{eq:linSys}, which makes the method less black-box than state-shifting TTNS-DMRG. 

While the inexact Lanczos and other methods to directly target excited states are less black-box than DMRG-based methods, they make it possible to reliably compute highly excited states. We demonstrated this by using the TTNS inexact Lanczos method to target the Fermi resonance doublet of the Zundel ion around $\unit[1000]{\icm}$, therefore avoiding using state-shifting TTNS-DMRG, which requires  computing all of the 120 lower-lying states before reaching the doublet.\cite{larssonAccurateFullDimensionalComputations2026}
Starting from an initial guess that purposely does not describe the correct physics of the Fermi resonance states,  we obtained wavefunction cuts that were qualitatively close to the reference after just one to two Lanczos iterations.\cite{ranoComputingExcitedEigenstates2025} 
We also studied the 33-dimensional, very highly correlated Eigen ion and targeted dense regions containing up to 18 states within $\unit[5]{\icm}$ . 
Even in this case, 
the inexact Lanczos method required only  between 3 and 11 iterations to obtain energy errors within $1.8$ and $\unit[20]{\icm}$. For the used bond dimension of $D=70$, these errors can be considered converged and suffice for comparisons to experiments. 

\subsection{Vibronic excited states}
\label{par:appl_vibronic}
We now turn to the complex \ce{NO_3} radical,
whose Jahn-Teller and pseudo-Jahn-Teller effects lead to strong vibronic couplings and counter-intuitive vibrational dynamics.\cite{Spectroscopy2023neumark}
Previously, we used state-shifting TTNS-DMRG simulations using curvilinear coordinates and diabatic neural-network potential energy surfaces.\cite{Diabatic2019williams,larsson2500VibronicEigenstates2024}
Taking into account the electronic $\tilde{X}^2A_2'$ ground state, the two degenerate $\tilde{A}^2E^{\prime \prime}$ states, and the two degenerate $\tilde{B}^2E'$ states, we computed 2500 vibronic states associated with the  $\tilde{X}^2A_2'$ ground state.
This included excitation energies up to $\unit[6,000]{\icm}$, just $\unit[700]{\icm}$ short of the electronic $\tilde{A}^2E^{\prime \prime}$ states.
Our assignment of the 180 lowest-energy states revealed previous misassignment and strong non-Born-Oppenheimer and vibrational angular momentum couplings.
Despite the large number of computed states,
due to a quasi-continuum of vibronic states arising between electronic transitions, it is virtually impossible to push the state-shifting approach to reach states associated with electronic excitations. Here, we demonstrate that both the inexact Lanczos and the FEAST methods are able to overcome this issue. Specifically, we  target the first 4 vibronic states associated with the electronic $\tilde{B}^2E'$ excitation, which is  $\unit[\sim 15,000]{\icm}$ above the ground state zero-point energy.

We now provide details on our computations. %
Our target vibronic states allow for a very good initial guess by first computing vibronic states and their energies only on the  two high lying $\tilde{B}^2E'$ electronic states using state-shifting TTNS-DMRG, omitting couplings to the three lower diabatic electronic states. 
After we computed the guesses, we then turned on the coupling for the 
the inexact Lanczos and FEAST optimizations.

\begin{figure}[!htbp]
    \vfill
       \begin{center}
    \includegraphics[width=1.0\linewidth]{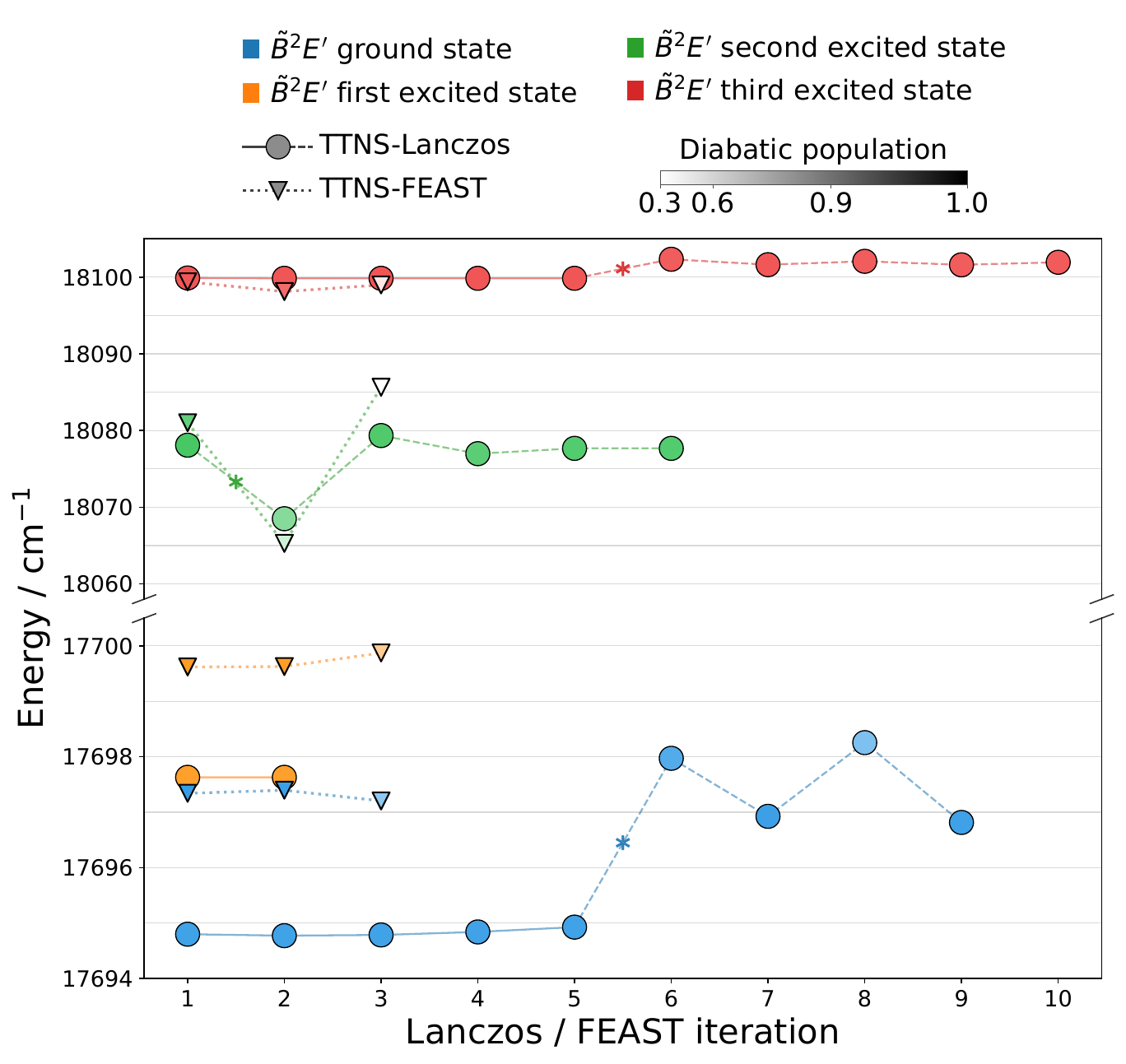}
    \caption{Energy convergences for the TTNS inexact Lanczos (circles) and TTNS-FEAST (triangles) algorithms for \ce{NO_3}. Shown are the first four vibronic states associated with the $\tilde{B}^2E'$ electronic states.
    The marker shade corresponds to the $\tilde{B}^2E'$ diabatic population (compare with the colorbar). The asterisk indicates a restart of the Lanczos iterations with updated guess and target energy. 
    The initial guesses have energies of $17416$, $17419$, $17817$, and $\unit[17826]{\icm}$, respectively. Note the large energy differences of the initial guesses and the states after the first iteration.
    FEAST uses the expanded space variant.
    }
    \label{fig:NO3_lanczos_feast_energies}
           \end{center}
           \newpage
\end{figure}

To optimize the energy target $\sigma$ of the inexact Lanczos method,  after five Lanczos iterations we restarted the iterations to update the guess vector and targeted energy, unless already converged. We computed states one-by-one, with the previously calculated states shifted in energy, following \autoref{eq:state_shifting}. 
FEAST instead optimizes all four targeted states in a single run, for which we used a $\unit[900]{\icm}$-wide energy window to cover energies of all requested states, %
 and we used $N_q=3$ Gauß-Legendre quadrature points.
Throughout, we used a bond dimension of $D=50$, which gives energy errors smaller than that of the potential energy surface. The PESs were approximated by an MPO with bond dimension $600$. To identify the targeted states, we followed the diabatic population in $\tilde{B}^2E'$ and select states that have a diabatic population close to one.

\autoref{fig:NO3_lanczos_feast_energies} illustrates energies and diabatic populations as function of iteration for inexact Lanczos and the expanded space FEAST variant.
Similar to our previous experience with the vibrational Zundel and Eigen ions,
the first iteration significantly improves the initial guess and already provides qualitative convergence. In this case, throughout, the improvement leads to an energy shift of $\sim$$\unit[+300]{\icm}$.
Afterwards, the energy is already close to being converged with a maximum energy change of $\unit[20]{\icm}$ ($\unit[11]{\icm}$) for the second excited state obtained with TTNS-FEAST (TTNS inexact Lanczos).
Overall, Lanczos and FEAST agree well with each other.
The best FEAST iteration and the best (i.e.~the last) Lanczos iteration find the same state with $\braket{\Psi_\text{FEAST}}{\Psi_\text{Lanczos}}^2$ ranging from $0.91$ to $0.99$ . Taking all iterations into account, FEAST and Lanczos agree within $\unit[4]{\icm}$ for all states except the second excited state, where for FEAST the diabatic populations indicate divergence to a different state. For this state, the energy difference between FEAST and Lanczos is $\unit[17]{\icm}$, which is still below the PES accuracy.
The Lanczos convergence of the ground state displays some oscillations after the restart, which, however, appear on an energy range of just $\unit[1.5]{\icm}$.

As wavefunctions are harder to converge than energies,~\cite{larssonAccurateFullDimensionalComputations2026}
it is instructive to analyze the convergence using 
wavefunction cuts. For the second excited state, they are shown in \autoref{fig:NO3wfcuts} as function of iteration. 
Compared to the initial guess in panel (a), which does not include couplings to the other electronic states,
the converged Lanczos results in panel (d) show significant differences, which are already noticeable after the first iteration shown in panel (b).
Iteration 2 in panel (c) indicates an outlier, which is also noticeable in the energy convergence in \autoref{fig:NO3_lanczos_feast_energies} (green curves). 
In contrast, and despite good energy convergence, the first FEAST iteration in panel (e) is closer to the initial guess and the third iteration shows significant divergence, which is also seen from the low diabatic population in \autoref{fig:NO3_lanczos_feast_energies}.
\begin{widetextnolines}
    \vspace{2.2\baselineskip}
    \centering
    \includegraphics[width=1.0\linewidth]{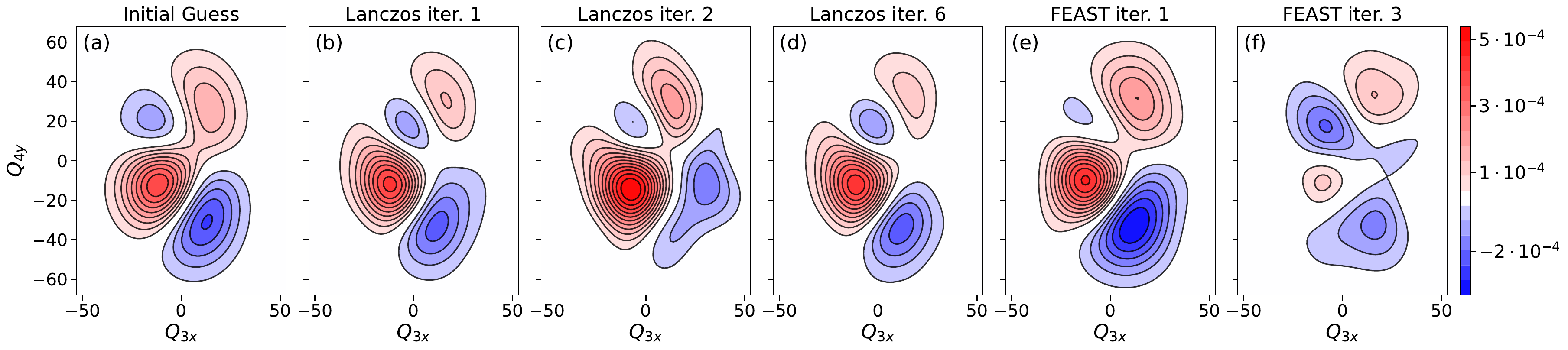}
        \captionof{figure}{Wavefunction cuts obtained for the second excited vibronic state associated with the  $\tilde{B}^2E'$ excitation. %
    Shown are cuts along the normal modes $Q_{3x}$ and $Q_{4y}$ for the first of the two $\tilde{B}^2E'$ diabatic states for (a) the initial guess, (b) Lanczos iteration 1, (c) Lanczos 2, (d) Lanczos iteration 6, (e) FEAST iteration 1 and (f) FEAST iteration 3. Iteration 3 of FEAST has a diabatic population of 0.30, which explains the significant difference in the wavefunction.
    The normal mode definition is taken from \lit{larsson2500VibronicEigenstates2024}.}
    \label{fig:NO3wfcuts}
\end{widetextnolines}

\begin{figure}[!htbp]
    \centering
   \includegraphics[width=1.0\linewidth]{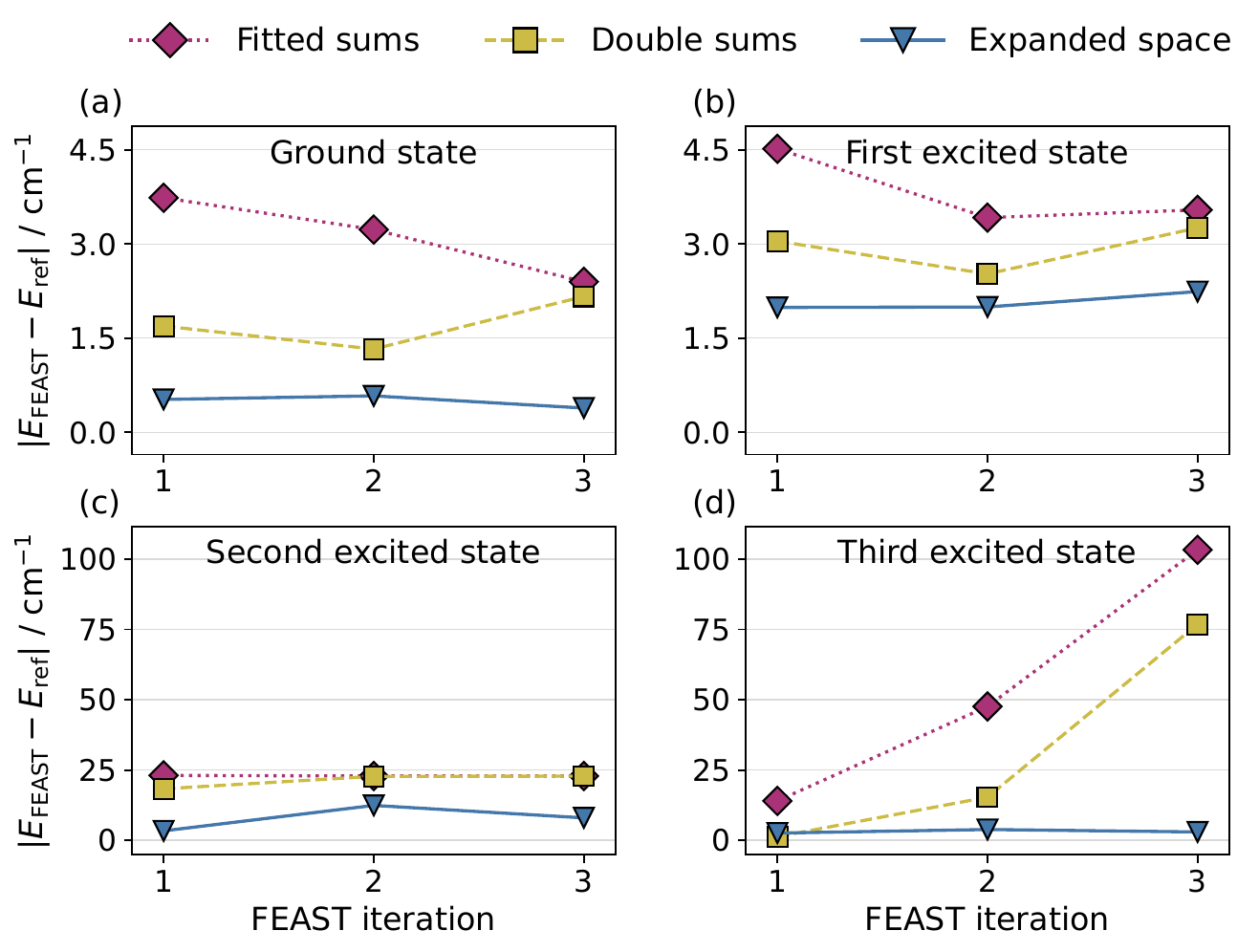}
    \caption{\ce{NO3} FEAST energy convergence for the three defined variants from \autoref{par:FEAST}. 
    Shown is the energy error as function of FEAST iterations for vibronic states 1-4 associated with $\tilde{B}^2E'$. 
    As reference energy, we use the last Lanczos iteration energy.}
    \label{fig:NO3_feast_method_benchmark}
\end{figure}

\, \newline
\, \newline

So far, we only used the expanded space FEAST variant. We now compare it with the two other variants discussed in \autoref{par:FEAST}, including the original ``double sums'' form, which is shown in \autoref{fig:NO3_feast_method_benchmark}.
Due to the approximate summation of \autoref{eq:summation_FEAST}, the ``fitted sums'' variant has the largest error but overall follows the same trend as the more accurate ``double sums'' variant. 
Instead, the ``expanded space'' variant gives energies closest to the Lanczos references 
for all four targeted vibronic states. This is due to the larger variational flexibility of this variant.
However, as shown by the diabatic population, energy convergence does not necessarily mean convergence to the same state.
Convergence to different electronic states might be due to the expanded space, which gives up the state projection operator motivation of FEAST, cf.~\autoref{eq:feast_projector}. 
In contrast, the two other variants do converge to the correct diabatic state (not shown), but the energy convergence is worse, particularly for the third excited state shown in \autoref{fig:NO3_feast_method_benchmark}(d). 

\begin{figure}[!htbp]
    \centering
    \includegraphics[width=1.0\linewidth]{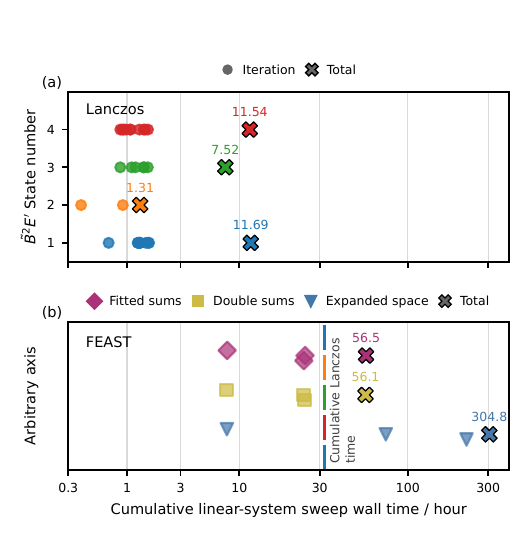}
  \caption{Runtime comparison of inexact  Lanczos (a) with FEAST variants (b) for \ce{NO3}. Shown is the cumulative runtime to solve the linear system, which is the main bottleneck, as function of iteration number. 
  The Lanczos runs target each state individually whereas the FEAST runs target all states at once. 
  The cumulative total runtime of the Lanczos computations is shown as a dashed colored vertical line in (b). 
  The Lanczos computations were carried out on two Intel 32-Core Xeon Gold 6530 2.1GHz CPUs, whereas the FEAST computations were carried out on two AMD 16-Core Turin 9175F 4.2GHz CPUs. In this case, the AMD CPUs are $\sim30\%$ faster than the Intel CPUs.}
    \label{fig:NO3_runtime}
\end{figure}

The FEAST convergence could be improved by using smaller energy windows, larger bond dimensions, more quadrature points and tighter convergence parameters.
However, this increases the runtime and FEAST already performs significantly slower than Lanczos, as we will discuss now.
\autoref{fig:NO3_runtime} shows the cumulative wall time necessary to perform the linear system sweeps to solve \autoref{eq:linSys}, the main bottleneck. 
Throughout, the inexact Lanczos method shown in \autoref{fig:NO3_runtime}(a) requires 
less than 12 hours to get a converged state.
Overall, to get all four states, the Lanczos method needs 32 hours. 
Note that we did not test and exploit that some Lanczos runs often can converge multiple states simultaneously, which would significantly reduce the runtime.
In contrast, the different FEAST variants require between 56 and 300 hours for the third iteration, which is not fully converged. 
Note that the FEAST simulations were performed on CPUs that were $\sim30\%$ faster than those used for the Lanczos method.
While the expanded space variant could be improved by shrinking the basis size after each iteration, overall, for this specific example, the inexact Lanczos optimizations perform better. 
Its 32 hour runtime for all four states, however, is still much larger than that of a ground state DMRG simulation, which in this case took 17 minutes using the same, not fully optimized setup. While state-shifting TTNS-DMRG is not able to target such highly excited vibronic states, this still indicates the need for further developments for more efficient excited-state methods. 

\subsection{Electronic excited states}

We now demonstrate how the TNS inexact Lanczos algorithm transfers to electronic structure.
To this end, we extended our inexact Lanczos interface~\cite{GitHubEigensolverLarsson} 
to the block2 program.\cite{Block22023zhai} 
As an example, we target excited-state 
potential energy curves (PECs) of \ce{N2}
for symmetry sectors $^3\Pi_u$ and $^3\Pi_g$, which have proven challenging in the literature.\cite{Potential2026hammami} 

We now discuss the simulation details.
We used PySCF for the mean-field optimizations,~\cite{Python2026sun}
for which we used the cc-pVDZ basis.\cite{Gaussian1989dunning}
The DMRG optimizations employed the frozen core approximation, two-site DMRG and SU(2) symmetry.\cite{Spinadapted2012sharma} We used the UCCSD(T) spin-restricted natural orbitals and ordered them by a genetic algorithm.\cite{Convergence2005moritz,Abinitio2015olivares-amaya}
The MPS was approximated with a bond dimension of $D=900$, giving energy errors of $\sim\unit[0.5]{mE_h}$.  We obtained the initial Lanczos target energies, $\sigma$, at the $\unit[1.6]{a_0}$ geometry in each symmetry sector by
adding the configuration interaction singles excitation energy to the DMRG $^1\Sigma$  ground state energy. 
Next, we performed three (one for each state) PEC scans, starting  with the Lanczos solutions at the $\unit[1.6]{a_0}$ geometry,  by tracking maximum overlap between Lanczos vectors at each geometry with $\sigma$ being chosen as the previous geometry's energy. We computed the residuals from all Lanczos solutions at the final $\unit[4.5]{a_0}$ geometry from the first set of PEC scans. We then optimized the solutions with the five lowest residuals at this geometry by applying the Lanczos algorithm again using their vector and energy %
as the guess vector and $\sigma$.
Finally, to ensure full convergence, we performed the maximum-overlap inexact Lanczos scans again for these states, this time from $\unit[4.5]{a_0}$ to $\unit[1.6]{a_0}$, 
followed by a further refinement of some outliers with poor residuals.
As reference solutions, we compare our inexact Lanczos energies with DMRG results obtained from state-averaged DMRG followed by state-specific refinement using state shifting.

\begin{figure}[!htbp]
    \centering
  \includegraphics[width=1.0\linewidth]{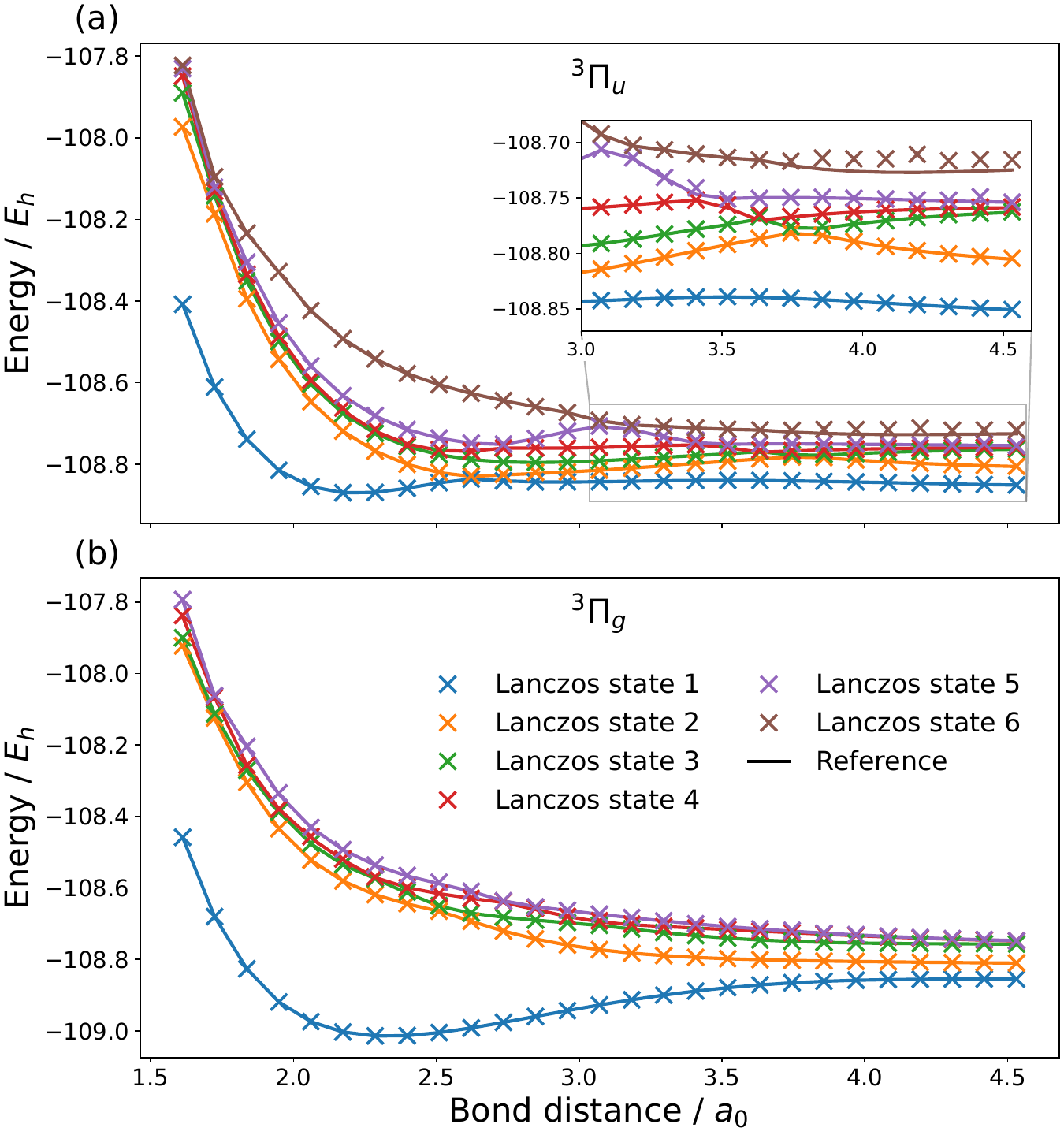}
    \caption{Potential energy curves of N$_2$ for the first six $^3\Pi_u$ states (a), and the first five $^3\Pi_g$ states (b).
    The solid lines denote state-shifting TTNS-DMRG reference energies, and the crosses denote TTNS inexact Lanczos energies.}
    \label{fig:N2_lanczos}
\end{figure}

The PECs obtained with the TNS inexact Lanczos method are compared with the state-average DMRG references in  \autoref{fig:N2_lanczos}(a) for symmetry sector $^3\Pi_u$ and in \autoref{fig:N2_lanczos}(b) for $^3\Pi_g$.
As illustrated, the inexact Lanczos method successfully targeted the PECs of the first six $^3\Pi_u$ and first five  $^3\Pi_g$ states.
The only outlier is the sixth $^3\Pi_u$  state  in \autoref{fig:N2_lanczos}(a), for which some root flipping to the seventh state  is noticeable around $\unit[4]{a_0}$ (see the inset). We confirmed the root flipping by comparing to state-shifting TNS-DMRG of the seventh state.  For the sake of demonstrating the method, we refrained from a further refinement.
Overall, the inexact Lanczos energies reliably reproduce all excited states, even at avoided crossings.

How fast is the inexact Lanczos method, compared to state-averaged DMRG? 
A full runtime comparison is not possible, as we used more compute nodes for the reference DMRG computation than for the Lanczos computation. However, we repeated one optimization using the same number of nodes %
at the $\unit[2.6]{a_0}$ bond distance, which was the most difficult to converge. 
There, we found the total runtime of the reference DMRG to be comparable to a single Lanczos computation. However, in this example we only targeted at most the seven lowest states, which are not challenging for the state averaged approach. As discussed in \autoref{sec:methods}, the inexact Lanczos method can easily be extended to target high-lying states, such as core excitations, which are out of reach with state-averaged DMRG without additional approximations.\cite{Density2026bassi}
\section{Conclusions and Outlook}
\label{sec:conclusions}

In this Perspective, we discussed and illustrated how to target excited states with tensor network states (TNSs) for vibrational, vibronic and electronic molecular systems. 
Overall, there are two main categories of methods for targeting excited states with TNSs. The first category consists of local approaches based on modifications of variational ground state methods such as the DMRG. %
Although these approaches include a diverse range of techniques, they often suffer from state flipping and convergence issues. For targeting even thousands of low-energy states, the state-shifting method is very powerful. However, all methods in this category are unable to target very high-lying energy states of complex molecules.

The second category of excited-state methods focuses on adaptations of matrix-vector eigensolvers to tensor network formats.
All of the most powerful methods in this category, which includes MSBII, FEAST, and inexact Lanczos, rely on an approximate spectral shift-and-invert transformation and on the construction of a subspace that approximates the targeted eigenspace. 
From this subspace, excited states are extracted by diagonalizing the projected Hamiltonian.
To our view, this combination of the shift-and-invert transformation with subspace methods is one of the most powerful approaches for targeting excited states, particularly in energy regions with a high density of states. 
The main differences between these eigensolvers are their way to target the desired energy region and to construct the subspace. 
In their tensor network implementations, analytical properties such as the orthogonality of the subspace vectors and the accuracy of spectral projectors are only approximately preserved. Thus, the differences between MSBII, FEAST and inexact Lanczos can be viewed more as a design philosophy, i.e., different realizations of a common strategy rather than strictly distinct methods. 
Moreover, these methods can be combined with local approaches from the first category, as demonstrated by our combination of inexact Lanczos with state shifting of previously converged states, which improves the eigensolver performance.

We illustrated the performance of these methods by showing examples for vibrational, vibronic, and electronic systems.
All of our examples were performed with the same TNS machinery, meaning that the same implementation is used for the vibrational/vibronic and the electronic problem with only a change in the interface for the respective vibrational or electronic structure DMRG codes.\cite{GitHubEigensolverLarsson}
For the specific vibronic example of \ce{NO_3}, we showed that, compared with TTNS-FEAST, the TTNS inexact Lanczos method appears to be better suited to reliably and efficiently converge to the correct states. Although the Lanczos calculations were performed state after state, in contrast to FEAST,  which targets an energy window, they showed a shorter runtime overall. Moreover, we did not exploit the opportunity provided by some Lanczos runs that can converge multiple states simultaneously. In general, the TTNS inexact Lanczos method allows for the targeting of all states in a given energy interval by multiple fast, exploratory Lanczos computations with different shifts, combined with refinement optimizations.

Despite their efficiency, shift-and-invert methods often require a careful choice of several numerical parameters controlling tensor approximations, subspace construction and convergence. Their implementations are therefore not yet fully automated. Consequently, targeting highly excited states in dense spectral regions and computing several states close in energy remains a difficult task.
If the targeted states of interest belong to the first $\sim$500 low-lying excited states,
the state-shifting TTNS-DMRG remains the method of choice, even if more states than necessary need to be computed. Our work demonstrated that state-shifting TTNS-DMRG enables fast, accurate and essentially black-box excited-state optimizations with reliable error estimates.\cite{larssonBenchmarkingVibrationalSpectra2025,larssonAccurateFullDimensionalComputations2026}

Promising ideas from different fields could improve TNS excited-states methods. One potential direction involves methods based on variational principles specifically designed for targeting excited states. Zhao and Neuscamman~\cite{Efficient2016zhao} introduced an excited-state variational principle based on minimizing a modified objective function,
illustrated for multiple electronic structure methods applied to small molecules. 
Shea et al.~\cite{Generalized2020shea} subsequently generalized this principle to select states based on specific properties and demonstrated improved optimization efficiency for several small organic molecules. %
More recently, Giuliani et al.~\cite{giulianiVariationalLowenergySubspaces2026} introduced an improvement of the state-shifting approach for nonorthogonal Slater determinants, where several states are optimized simultaneously and not one-by-one. 

Another encouraging route is to exploit physical information to simplify the excited-state targeting. Methods from condensed-matter physics efficiently target those excited states
that can be described in terms of local perturbations of the ground state.\cite{Variational2012haegeman,Postmatrix2013haegeman} %
Recently,  Bassi et al.~\cite{Density2026bassi} used a related idea to compute core-excited electronic states by restricting the accessible electronic configurations. Finally, complementary approaches based on machine learning could help improve the accuracy and efficiency of excited-state calculations. For instance, Golub and Veis~\cite{Fast2026golub} recently presented a model that predicts corrections to electronic excitation energies of polycyclic hydrocarbons obtained from lower-cost DMRG computations, using more accurate DMRG computations as references. 
Finally, inexact Lanczos and related methods could be combined with large language model agents to automate excited state targeting.\cite{MultiAgent2026li,Automated2026li}

To conclude, the developments over the past decade in excited-state computation have expanded the possibilities for computing and analyzing spectra. Concerning their adaptation to tensor network formats, the main motivation is no longer to demonstrate the TNS ability to target excited states but rather to develop fully automated algorithms to identify and converge multiple states in densely populated energy regions of interest. Such developments would provide essential tools for computing electronic, vibronic and vibrational spectra as well as interpreting experimental observations.

\if\USEACHEMSO1
\begin{acknowledgement}
\else
\acknowledgements
\fi
This work was supported by the US
National Science Foundation (NSF) under award nos.~CHE-2312005 and CHE-2542456 (vibrational and vibronic states), and by the U.S.~Department of Energy, Office of Science, Office of Basic Energy Sciences under award no.~DE-SC0026361 (electronic states).
This research was conducted using the Pinnacles cluster (NSF MRI, no.~2019144)
using CENVAL-ARC compute resources on the Pinnacles cluster (NSF no.~2346744)
at the Cyberinfrastructure and Research Technologies (CIRT) at the University of California, Merced.
\if\USEACHEMSO1
\end{acknowledgement}
\fi

\if\USEACHEMSO1
\clearpage

\fi

\end{document}